# Spiral-phase control of *p*-wave tunneling magnetoresistance

Zhonglin He, Himanshu Mavani and Evgeny Y. Tsymbal[*]

*Department of Physics and Astronomy & Nebraska Center for Materials and Nanoscience, University of Nebraska, Lincoln, Nebraska 68588-0299, USA*

*P*-wave magnets are compensated magnets whose electronic bands exhibit spin splitting that is odd under momentum inversion, even in the absence of spin-orbit coupling. In a magnetic tunnel junction with spiral *p*-wave electrodes (*p*-wave MTJ), reversing the chirality of one electrode changes the conductance, producing tunneling magnetoresistance (TMR). Here we predict that the relative spiral phase $\varphi$ continuously tunes the conductance at fixed, equal electrode chiralities and can reverse the sign of TMR. Changing $\varphi$ rotates the spin polarization of the current on each magnetic sublattice while preserving the net spin polarization at each momentum. In the weak-tunneling limit, the conductance varies with $\cos\varphi$ for electrodes with the same chirality and is phase independent for electrodes with opposite chiralities, giving the *p*-wave TMR a cosine dependence on $\varphi$. First-principles calculations for $MnAu_2$/*h*-BN/$MnAu_2$ predict that changing $\varphi$ from 0 to $\pi$ alters the TMR from 221% to 50.9% at the Fermi energy and reverses it from +305% to −16.3% at 0.16 eV above it. Our results identify the relative spiral phase as a new control parameter in *p*-wave MTJs, enabling continuous resistance tuning beyond the binary readout of conventional MTJs.

Magnetic tunnel junctions (MTJs) are the basic elements of magnetic random-access memory [1]. A conventional MTJ consists of two ferromagnetic electrodes separated by a thin insulating barrier. Spin-dependent tunneling leads to different resistances for parallel and antiparallel alignments of the electrode magnetizations. This effect, known as tunneling magnetoresistance (TMR), enables electrical readout of the two magnetic states.

Antiferromagnets are attractive as MTJ electrodes because they produce weak stray fields, are robust against magnetic perturbations, and support ultrafast exchange-driven spin dynamics [2, 3]. To produce TMR, the tunneling states in each electrode must have a spin polarization that depends on its magnetic order, so that reorienting the order in one electrode changes the spin overlap across the barrier. Theory predicts that noncollinear antiferromagnets meet this condition through momentum-dependent spin polarization [4–6]. Room-temperature TMR has been observed in all-antiferromagnetic tunnel junctions with noncollinear antiferromagnetic electrodes [7–9]. Momentum-dependent spin polarization also occurs in altermagnets, a class of collinear antiferromagnets whose nonrelativistic spin splitting is even under momentum inversion [10, 11]. Theory predicts that this spin polarization can give rise to TMR in junctions with altermagnetic electrodes [12,13].

Spin polarization can also be odd under momentum inversion, as in *p*-wave magnets. Coplanar spin spirals can realize this symmetry in the absence of spin-orbit coupling (SOC) [14–16]. Evidence for *p*-wave magnetism has been reported in Rh-doped $Gd_3Ru_4Al_{12}$ [17] and $NiI_2$ [18], and $MnAu_2$ has been proposed as a metallic candidate [19]. In a *p*-wave MTJ with spiral electrodes, reversing the chirality of one electrode reverses its net spin polarization at each transverse wave vector. The conductance depends on the spin overlap of the tunneling states across the barrier and can therefore differ between configurations with equal and opposite spiral chiralities [16, 20, 21]. Calculations for coupled helimagnets also found that the conductance depends on the angle between the interfacial moments [22]. Experiments have demonstrated voltage-driven chirality switching in $NiI_2$ [18] and switching by field-assisted current pulses in $MnAu_2$ films [23, 24], building on earlier demonstrations of electrical chirality control [25, 26].

Even at fixed chirality, a spin spiral can slide continuously, changing its phase [27, 28]. The spiral phase has been detected electrically in $CrNb_3S_6$ [27], and signatures of current-induced sliding have been reported in $MnAu_2$ films [29]. In the absence of SOC, sliding rotates all moments within the spiral plane while preserving the band structure and the net spin polarization at each momentum [14, 28]. In an MTJ with two spiral electrodes, sliding one spiral changes the angle between moments on corresponding sublattices across the barrier. The sensitivity of TMR to spin-polarized currents on individual antiferromagnetic sublattices [30] suggests that the relative spiral phase can tune the conductance of a *p*-wave MTJ without changing either electrode’s chirality.

In this Letter, we predict that varying the relative spiral phase continuously tunes the resistance of a *p*-wave MTJ at fixed, equal electrode chiralities. Our tight-binding model traces this effect to the rotation of the current spin polarization on each magnetic sublattice, which alters the alignment of these polarizations across the barrier. In the weak-tunneling limit, the TMR has a cosine dependence on the relative spiral phase. First-principles calculations for $MnAu_2$/*h*-BN/$MnAu_2$ predict that varying the phase substantially changes the TMR at the Fermi energy and can reverse its sign over a range of energies above it. Spiral-phase control thus extends the two-state readout of conventional MTJs by providing a continuous range of junction resistances.

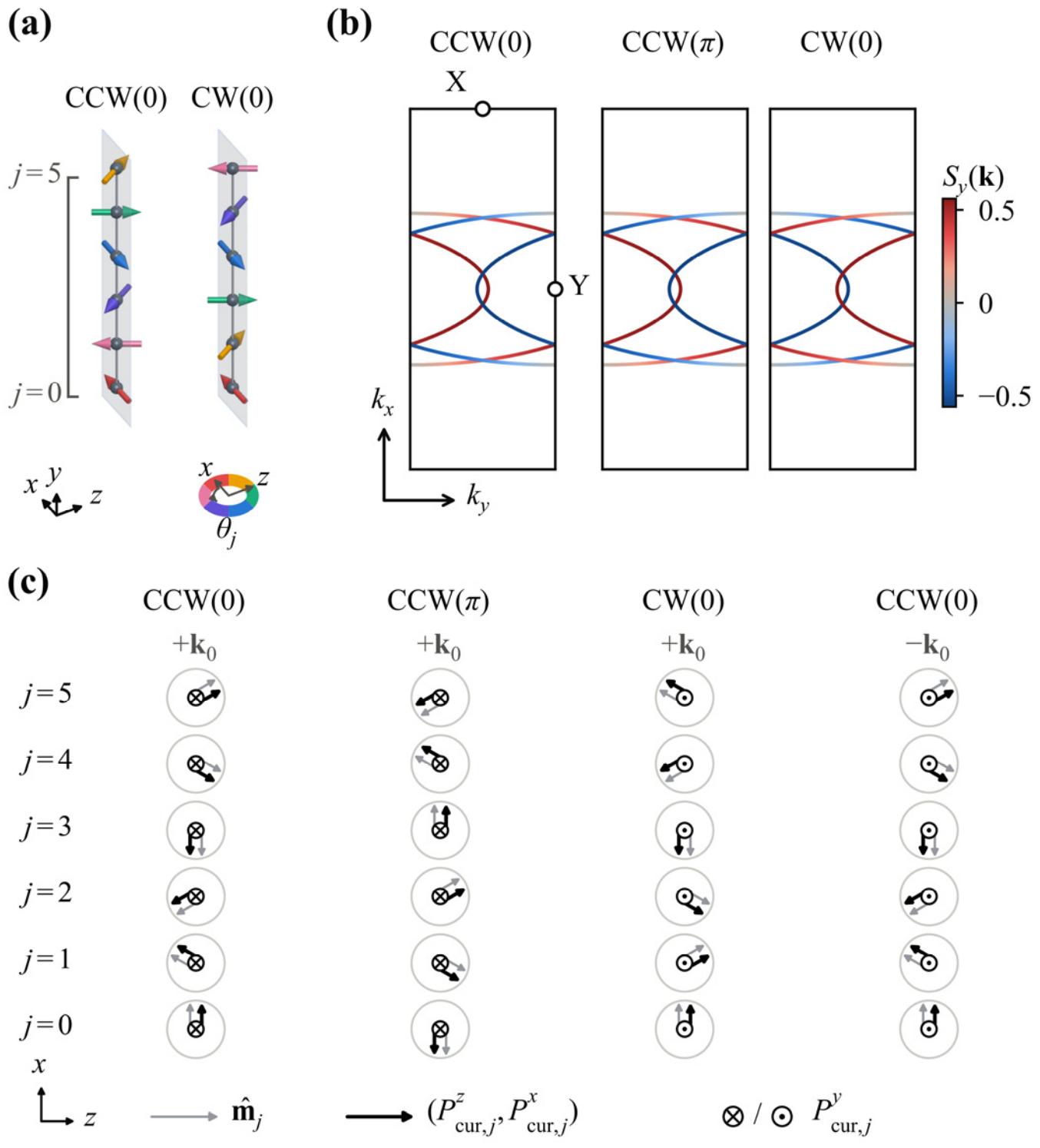

**FIG. 1.** (a) $\mathrm{CCW}(0)$ and $\mathrm{CW}(0)$ configurations of the $N = 6$ model. Arrow colors indicate $\theta_j$. (b) Fermi-surface cuts at $k_z = 0$, colored by $S_y(\mathbf{k})$. Open circles mark $\mathrm{X} = (1/2,0)$ and $\mathrm{Y} = (0,1/2)$ in fractional coordinates $\mathbf{k}_\parallel = (k_x, k_y)$ of the Brillouin zone. (c) $\mathbf{P}_{\mathrm{cur},j}$ at $E_F$ for the indicated configurations at $\pm\mathbf{k}_0$, with $\mathbf{k}_0 = (0,1/4)$. Gray arrows show $\hat{\mathbf{m}}_j$, and black arrows show the direction of $P^{x,z}_{\mathrm{cur},j}$. A dot (cross) denotes positive (negative) $P^y_{\mathrm{cur},j}$, with $+y$ out of the page.

We consider a single-orbital tight-binding model of a spiral *p*-wave magnet without SOC. With lattice constant $a = 1$, the spiral wave vector is $\mathbf{q} = Q\hat{\mathbf{y}}$, where $Q = 2\pi/N$ and $N \geq 3$. The $N$ magnetic sublattices in one spiral period are labeled by $j = 0, \ldots, N-1$ [Fig. 1(a)]. The Hamiltonian is

$$
\begin{aligned}
H = &\sum_{\mathbf{r}} c^\dagger_{\mathbf{r}} \left( V_M \sigma^0 - J_{\mathrm{ex}} \hat{\mathbf{m}}_j \cdot \boldsymbol{\sigma} \right) c_{\mathbf{r}} \\
&- \sum_{\mathbf{r},\nu} t_\nu \left( c^\dagger_{\mathbf{r}+\hat{\boldsymbol{\nu}}} c_{\mathbf{r}} + \mathrm{h.c.} \right),
\end{aligned}
\tag{1}
$$

where $c^\dagger_{\mathbf{r}} = (c^\dagger_{\mathbf{r}\uparrow}, c^\dagger_{\mathbf{r}\downarrow})$ is the electron creation operator at site $\mathbf{r}$, $\sigma^0$ is the unit matrix, and $\boldsymbol{\sigma}$ denotes the Pauli matrices. $V_M$ is the on-site energy, $J_{\mathrm{ex}}$ the $s$–$d$ exchange coupling, and $t_\nu = t$ the nearest-neighbor hopping along $\nu = x, y, z$. The magnetic moments point along $\hat{\mathbf{m}}_j = (\cos\theta_j, 0, -\sin\theta_j)$, with $\theta_j = \chi Q j + \varphi$, where $\varphi = \theta_0$ is the spiral phase. The chirality $\chi = \mathrm{sgn}[\hat{\mathbf{q}} \cdot (\hat{\mathbf{m}}_j \times \hat{\mathbf{m}}_{j+1})]$ is $+1$ for a counterclockwise (CCW) spiral and $-1$ for a clockwise (CW) spiral.

In the nonrelativistic limit, spin-group operations act separately on spin and real space [31–33]. The generalized translation $\mathcal{S} = [\mathcal{R}_y(\chi Q) \| \tau_{\hat{\mathbf{y}}}]$ combines a spin rotation by $\chi Q$ about $y$ with a translation by one lattice site along $y$ [34]. It leaves the spiral invariant and restricts the momentum-resolved net spin polarization to $\mathbf{S}(\mathbf{k}) = \sum_j \mathbf{S}_j(\mathbf{k}) = S_y(\mathbf{k})\hat{\mathbf{y}}$ (Sec. S2 in Supplemental Material [35]). The antiunitary symmetry $\Theta = [\mathcal{C}_{2y}\mathcal{T} \| \mathcal{E}]$, where $\mathcal{C}_{2y} = \mathcal{R}_y(\pi)$, $\mathcal{T}$ denotes time reversal, and $\mathcal{E}$ is the identity in real space, imposes $E(\mathbf{k}, S_y) = E(-\mathbf{k}, -S_y)$. At $\varphi = 0$, the combined mirror symmetry $[\mathcal{C}_{2x} \| \mathcal{M}_y]$, where $\mathcal{M}_y$ denotes reflection in the $xz$ plane, gives $E(k_x, k_y, k_z, S_y) = E(k_x, -k_y, k_z, -S_y)$. At arbitrary $\varphi$, the spin rotation in the combined mirror is about $\hat{\mathbf{m}}_0$. Since $k_x$ and $k_z$ enter the Hamiltonian only through scalar cosine terms, $S_y$ is even in $k_x$ and $k_z$ and odd in $k_y$, establishing the *p*-wave spin polarization.

In the absence of SOC, a phase shift corresponds to a global spin rotation about $y$, and chirality reversal at $\varphi = 0$ to a $\pi$ spin rotation about $x$. With $U_\nu(\beta) = e^{-i\beta\sigma_\nu/2}$, the corresponding Hamiltonians satisfy

$$
\begin{aligned}
H(\chi, \varphi) &= U_y(\varphi) H(\chi, 0) U^\dagger_y(\varphi), \\
H(+1,0) &= U_x(\pi) H(-1,0) U^\dagger_x(\pi).
\end{aligned}
\tag{2}
$$

Both transformations preserve the band structure. For corresponding states, a phase shift preserves $S_y$, whereas chirality reversal flips its sign. Accordingly, for $N = 6$, the $\mathrm{CCW}(0)$, $\mathrm{CCW}(\pi)$, and $\mathrm{CW}(0)$ configurations share the same Fermi-surface cut at $k_z = 0$ [Fig. 1(b)] and band structure along $k_y$ (Fig. S1). Although $\mathbf{S}(\mathbf{k})$ lies along $y$, the individual magnetic sublattices carry finite $S^{x,z}_j(\mathbf{k})$, which rotate with $\hat{\mathbf{m}}_j$ and remain collinear with it (Sec. S2 in Ref. [35]). A phase shift of $\pi$ reverses $S^{x,z}_j(\mathbf{k})$ (Fig. S2, $j = 1$).

For transport along $z$ at fixed $\mathbf{k}_\parallel = (k_x, k_y)$, the current flows through all magnetic sublattices in parallel. The spin polarization of the current associated with each magnetic sublattice is

$$
P^\alpha_{\mathrm{cur},j} = J^\alpha_j / J^0_j, \qquad \alpha = x, y, z, \tag{3}
$$

where $J^0_j$ is the charge current and $J^\alpha_j$ the current of spin component $\alpha$, both evaluated in linear response for the electrode of Eq. (1), which is uniform along $z$. Under the phase shift in Eq. (2), $P^{x,z}_{\mathrm{cur},j}$ rotate through the same angle as $S^{x,z}_j$, while $P^y_{\mathrm{cur},j}$ remains unchanged (Sec. S2 in Ref. [35]). Figure 1(c) illustrates this relation at $E_F$ and $\mathbf{k}_0 = (0,1/4)$, where $P^{x,z}_{\mathrm{cur},j}$ point in opposite directions for $\mathrm{CCW}(0)$ and $\mathrm{CCW}(\pi)$. Reversing the chirality or changing the transverse wave vector from $\mathbf{k}_0$ to $-\mathbf{k}_0$ flips the sign of $P^y_{\mathrm{cur},j}$. In a junction that is periodic in the interface plane, tunneling conserves $\mathbf{k}_{\parallel}$, and the conductance may reflect the phase-dependent alignment of the sublattice current spin polarizations across the barrier.

We then calculate this conductance for a spiral *p*-wave MTJ consisting of two semi-infinite electrodes described by Eq. (1), separated along $z$ by a nonmagnetic barrier [Fig. 2(a)]. The interface hoppings satisfy $v_L = v_R = v$. We fix the phase of the right electrode at $\varphi_R = 0$ and vary that of the left, so that the relative spiral phase is $\varphi = \varphi_L - \varphi_R$. For left and right electrode chiralities $\chi_L$ and $\chi_R$, we denote the junction conductance by $G_+(E, \varphi)$ for equal chiralities ($\chi_L \chi_R = +1$) and by $G_-(E, \varphi)$ for opposite chiralities ($\chi_L \chi_R = -1$). The tunneling conductance is given by

$$G(E, \varphi) = \frac{e^2}{Nh} \sum_{\mathbf{k}_{\parallel}} w_{\mathbf{k}_{\parallel}} \, T(E, \mathbf{k}_{\parallel}, \varphi), \tag{4}$$

where $T$ is the transmission calculated using the Green's function method [49, 50] and $w_{\mathbf{k}_{\parallel}}$ is the sampling weight (Sec. S3 in Ref. [35]). We define the *p*-wave TMR at relative spiral phase $\varphi$ as

$$\mathrm{TMR}(E, \varphi) = \frac{G_+(E, \varphi) - G_-(E, \varphi)}{G_-(E, \varphi)}. \tag{5}$$

Figure 2(b) shows $G_+(E_F, \varphi)$ and $G_-(E_F, \varphi)$ for $N = 6$ with the parameters in Table S1 [35]. As $\varphi$ increases from $0$ to $\pi$, $G_+(E_F, \varphi)$ decreases from $4.35 \times 10^{-4}\, e^2/h$ to $6.58 \times 10^{-5}\, e^2/h$, whereas $G_-(E_F, \varphi)$ remains close to $2.21 \times 10^{-4}\, e^2/h$. The conductances reverse their ordering and the *p*-wave TMR changes from $96.4\%$ to $-70.3\%$ [Fig. 2(c)].

To explain these contrasting phase dependences, we consider the weak-tunneling limit. At order $v_L^2 v_R^2$, the conductance contains only a phase-independent term and a first harmonic in $\varphi$. For the $\mathrm{CCW}(\varphi) - \mathrm{CW}(0)$ configuration, translating the entire junction by one lattice site along $y$ yields $G_-(E, \varphi) = G_-(E, \varphi + 2Q)$, which rules out the first harmonic for $N \geq 3$. The combined mirror symmetry makes both conductances even in $\varphi$, so the first harmonic of $G_+$ contains only a cosine term (Sec. S3 in Ref. [35]). Hence,

$$\begin{aligned} G_+(E, \varphi) &\simeq G_0(E) + G_{\mathrm{p}}(E) + G_{\mathrm{m}}(E) \cos \varphi, \\ G_-(E, \varphi) &\simeq G_0(E) - G_{\mathrm{p}}(E), \end{aligned} \tag{6}$$

and

$$\mathrm{TMR}(E, \varphi) \simeq \frac{2G_{\mathrm{p}}(E) + G_{\mathrm{m}}(E) \cos \varphi}{G_0(E) - G_{\mathrm{p}}(E)}. \tag{7}$$

Here $G_0$ is the spin-independent contribution, and $G_{\mathrm{p}}$ arises from $P^{y}_{\mathrm{cur},j}$, associated with the *p*-wave spin polarization $S_y$. Reversing the chirality of one electrode reverses $S_y$ and $P^{y}_{\mathrm{cur},j}$, accounting for the opposite signs of $G_{\mathrm{p}}$ in Eq. (6). The coefficient $G_{\mathrm{m}}$ arises from the in-plane components $P^{x,z}_{\mathrm{cur},j}$, associated with the sublattice spin polarization $S^{x,z}_j$. Although the in-plane components $S^{x,z}_j$ sum to zero over the sublattices of each electrode, the weak-tunneling conductance contains products of spin-dependent contributions from opposite sides of the barrier (Sec. S3 in Ref. [35]). For equal chiralities, varying $\varphi$ rotates $P^{x,z}_{\mathrm{cur},j}$ in one electrode [Fig. 1(c)]. This changes their alignment across the barrier, giving the $G_{\mathrm{m}}(E) \cos \varphi$ term in Eq. (6), much as the relative magnetization angle controls spin alignment in a ferromagnetic MTJ [51].

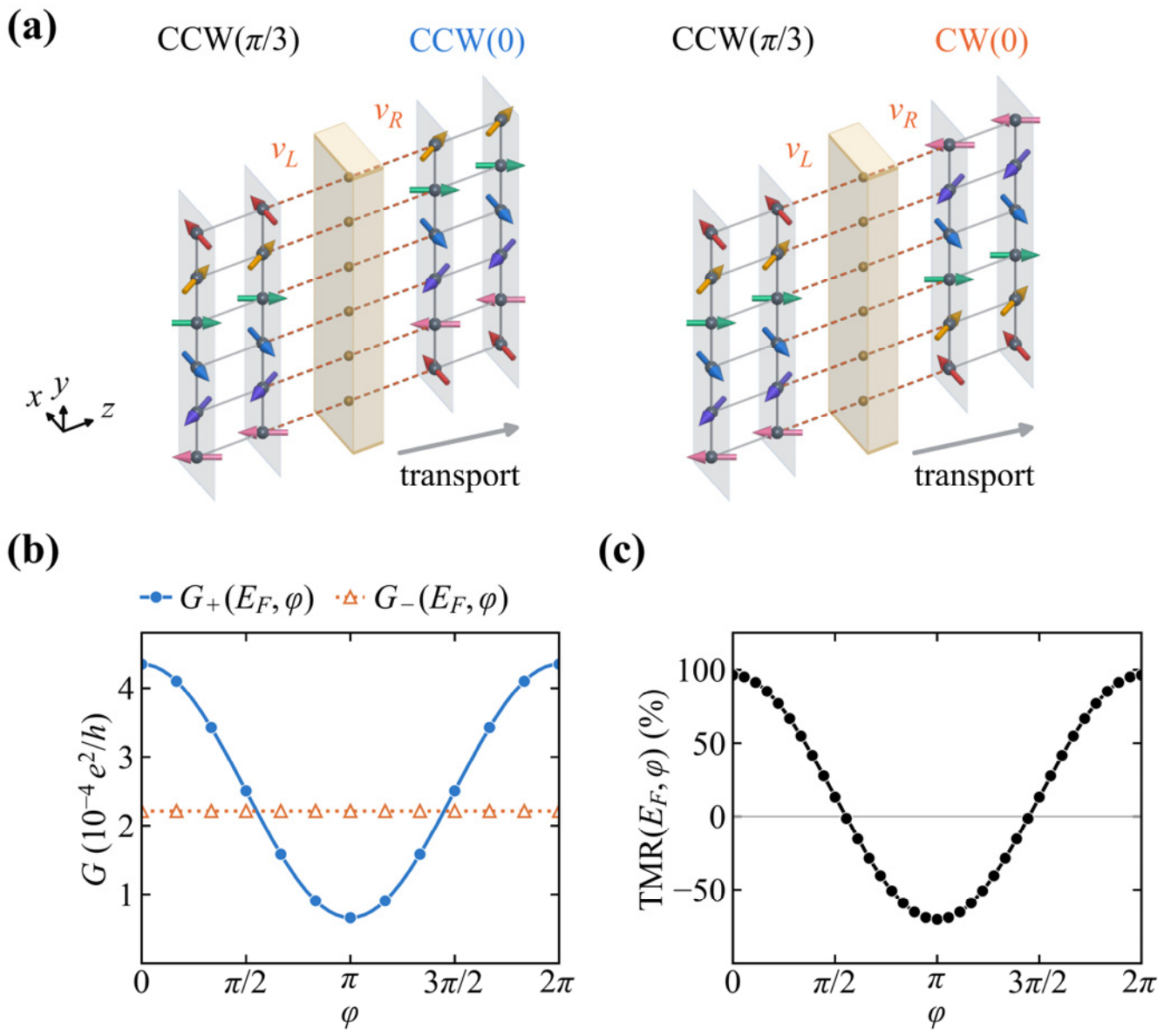

**FIG. 2.** (a) Spiral *p*-wave MTJ in the $\mathrm{CCW}(\pi/3) - \mathrm{CCW}(0)$ and $\mathrm{CCW}(\pi/3) - \mathrm{CW}(0)$ configurations. The yellow layer is the nonmagnetic barrier. Dashed lines denote interface hoppings $v_L = v_R = v$. (b) Tunneling conductances $G_+(E_F, \varphi)$ (filled circles) and $G_-(E_F, \varphi)$ (open triangles). (c) Calculated $\mathrm{TMR}(E_F, \varphi)$.

When $|G_{\mathrm{m}}(E)| > 2|G_{\mathrm{p}}(E)|$, varying $\varphi$ can reverse the sign of the *p*-wave TMR, even though $S_y$ in each electrode is unchanged by the phase shift. At the Fermi energy, Eq. (7) gives $\mathrm{TMR}(E_F, \varphi) \simeq [13.1 + 83.3 \cos \varphi]\%$ [Fig. 2(c) and Sec. S3 in Ref. [35]].

To test the predicted phase dependence in a material junction, we consider $MnAu_2$, a proposed spiral *p*-wave magnet [19]. In its body-centered tetragonal structure, the Mn moments are parallel within each sublattice and rotate about the $y$ axis from one sublattice to the next [52] [Fig. 3(a)]. The rotation angle of approximately $60^\circ$ at 5 K [53, 54] motivates our choice of a commensurate six-sublattice spiral with $Q = \pi/3$ for the first-principles calculations (Sec. S1 A in Ref. [35]). With $x \parallel [\bar{1}10]$, $y \parallel [001]$, and $z \parallel [110]$, the spiral wave vector lies along $y$, as in the model. In $MnAu_2$, the body-centered translation $\tau$ between neighboring Mn sublattices combines with a spin rotation by $\chi Q$ to give the generalized translation. The crystal mirrors give the same parity relations for $S_y$ as in the model (Sec. S4 in Ref. [35]). The Fermi-surface cuts in Fig. 3(b) show the resulting *p*-wave spin polarization $S_y$. Shifting the spiral phase leaves $S_y$ unchanged, whereas reversing the spiral chirality changes its sign. SOC has little effect on the band structure or $S_y$ near $E_F$ [Figs. S5(a) and S8(a)], so we neglect it in the transport calculations.

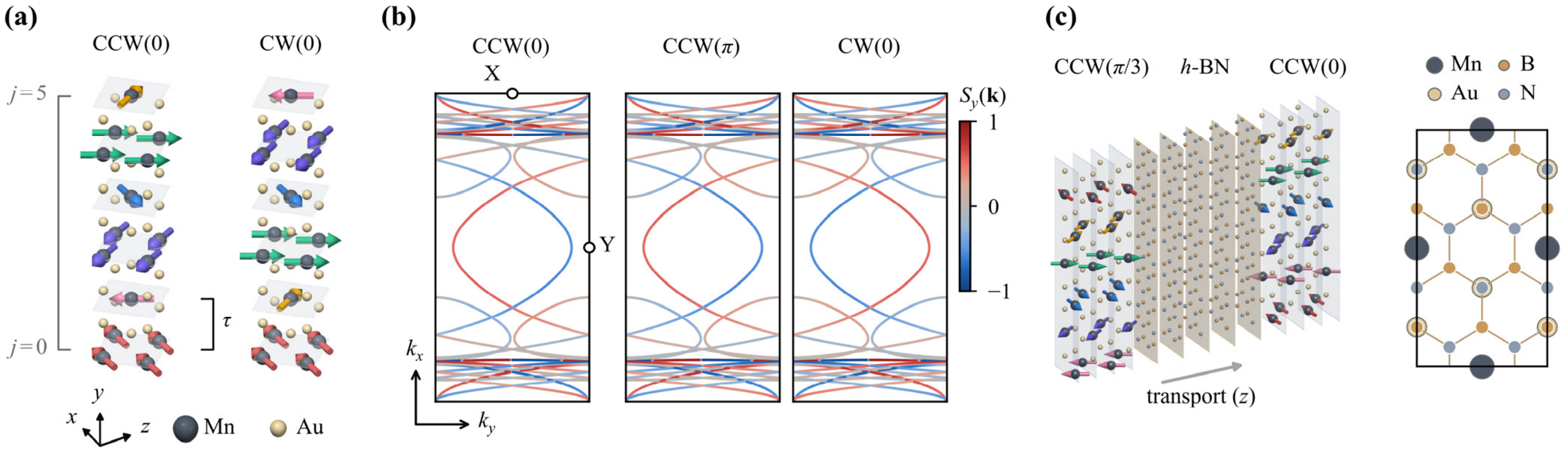

**FIG. 3.** (a) $\mathrm{CCW}(0)$ and $\mathrm{CW}(0)$ spirals in $MnAu_2$. The body-centered translation $\tau$ connects neighboring Mn sublattices. Arrow colors indicate $\theta_j$ as in Fig. 1(a). (b) Bulk Fermi-surface cuts at $k_z = 0$, colored by $S_y(\mathbf{k})$. (c) Relaxed $MnAu_2$/*h*-BN/$MnAu_2$ junction in the $\mathrm{CCW}(\pi/3)$–$\mathrm{CCW}(0)$ configuration. The top view on the right shows the interfacial configuration.

For the transport calculations, we construct an MTJ in which five layers of AA′-stacked *h*-BN separate the $MnAu_2$ electrodes along $z$ [Fig. 3(c)]. The spiral wave vector lies in the interface plane, as in [110]-oriented $MnAu_2$ films [23, 29], and $E_F$ lies well within the *h*-BN gap [Fig. S8(b)]. In the $\mathrm{CCW}(0)$–$\mathrm{CCW}(0)$ configuration, the moments on corresponding sublattices are parallel.

To determine how this alignment is reflected in the current, we first calculate $\mathbf{P}_{\mathrm{cur},j}$ for a uniform $\mathrm{CCW}(0)$ $MnAu_2$ electrode using a Wannier tight-binding Hamiltonian [55]. At $E_F$ and $\mathbf{k}_0 = (0,1/4)$, the calculated $P_{\mathrm{cur},j}^{x,z}$ are nonzero and point along $\hat{\mathbf{m}}_j$ on each Mn sublattice [Fig. S6(d) and Sec. S4 in Ref. [35]]. In the absence of SOC, a spiral phase shift of $\pi$ reverses $P_{\mathrm{cur},j}^{x,z}$ while preserving $P_{\mathrm{cur},j}^{y}$. $P_{\mathrm{cur},j}^{x,z}$ on corresponding sublattices are therefore parallel across the barrier in $\mathrm{CCW}(0)$–$\mathrm{CCW}(0)$ and antiparallel in $\mathrm{CCW}(\pi)$–$\mathrm{CCW}(0)$.

For the full junction, we obtain $G_+(E,\varphi)$ and $G_-(E,\varphi)$ by summing the transmission over $\mathbf{k}_\parallel$ for each chirality configuration [Eq. (4) and Sec. S1 C in Ref. [35]]. At $E_F$, increasing $\varphi$ from 0 to $\pi$ reduces $G_+(E_F,\varphi)$ from $4.98 \times 10^{-6}\,e^2/h$ to $2.34 \times 10^{-6}\,e^2/h$, consistent with the change from parallel to antiparallel alignment of $P_{\mathrm{cur},j}^{x,z}$ across the barrier, whereas $G_-(E_F,\varphi)$ remains close to $1.55 \times 10^{-6}\,e^2/h$ [Fig. 4(a)]. The resulting *p*-wave TMR decreases from 221% to 50.9% [Fig. 4(b)]. Its cosine dependence follows Eq. (7), and the inequality $2G_{\mathrm{p}}(E_F) > |G_{\mathrm{m}}(E_F)|$ keeps the TMR positive at all phases $\varphi$.

By contrast, at $E = E_F + 0.16$ eV, $|G_{\mathrm{m}}(E)| > 2|G_{\mathrm{p}}(E)|$, so increasing $\varphi$ from 0 to $\pi$ reverses the ordering of the two conductances [Fig. 4(a)] and changes the *p*-wave TMR from 305% to −16.3% [upper panel of Fig. 4(b)]. Over the calculated range from −0.20 to 0.20 eV relative to $E_F$, $\mathrm{TMR}(E,0)$ remains above 100%, whereas $\mathrm{TMR}(E,\pi)$ is negative from 0.12 to 0.20 eV above $E_F$ [lower panel of Fig. 4(b) and Sec. S5 in Ref. [35]].

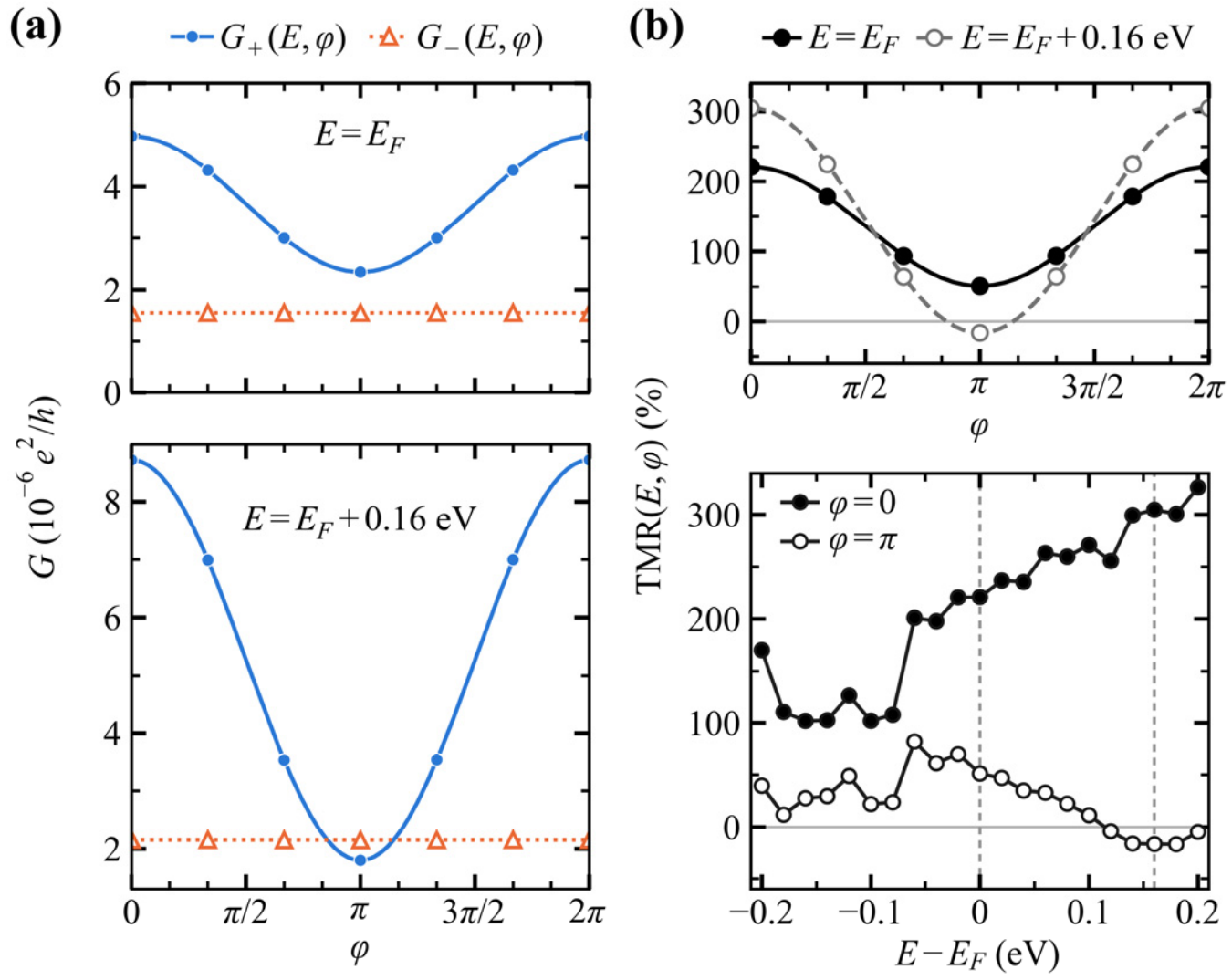

**FIG. 4.** (a) Tunneling conductances $G_+(E,\varphi)$ (filled circles) and $G_-(E,\varphi)$ (open triangles) of the $MnAu_2$/*h*-BN/$MnAu_2$ junction at $E = E_F$ (upper panel) and $E = E_F + 0.16$ eV (lower panel). (b) Upper panel: calculated $\mathrm{TMR}(E,\varphi)$ at $E = E_F$ (filled circles) and $E = E_F + 0.16$ eV (open circles). Lower panel: calculated $\mathrm{TMR}(E,0)$ (filled circles) and $\mathrm{TMR}(E,\pi)$ (open circles) as functions of $E - E_F$.

Current-induced sliding of the spiral in one electrode could tune the relative spiral phase $\varphi$ and thus the *p*-wave TMR. With $\varphi_R$ fixed, translating the spiral in the left electrode by a distance $d$ along $+y$ changes the relative spiral phase by $\Delta\varphi = -\chi_L|\mathbf{q}|d$. Signatures of spiral sliding were reported in [110]-oriented $MnAu_2$ films at current densities along $\mathbf{q}$ above a threshold of order $10^9\,\mathrm{A\,m^{-2}}$ [29]. In the geometry of Fig. 3(c), an in-plane current along $y$ could drive the spiral in one electrode, and the conductance measured along $z$ would probe the resulting phase shift. If intermediate phases can be set reproducibly and retained, a junction with electrodes of the same chirality could provide a continuum of programmable resistance states beyond the parallel and antiparallel readout states of conventional MTJs.

Phase control of the *p*-wave TMR may extend to junctions with other spiral *p*-wave electrodes. In the weak-SOC and weak-tunneling limits, Eq. (6) applies when the junction preserves the translation and combined mirror symmetries of the model. If translation symmetry is retained but no symmetry of the junction requires $G_+$ to be even in $\varphi$, the first harmonic of $G_+(E, \varphi)$ can acquire a phase offset (Sec. S3 in Ref. [35]). In either case, varying $\varphi$ reverses the sign of the TMR if the first-harmonic amplitude exceeds the magnitude of the phase-averaged difference between $G_+$ and $G_-$. One candidate electrode material is Rh-doped $Gd_3Ru_4Al_{12}$ [17], whose parent compound shows an emergent inductance attributed to current-driven spiral dynamics [56].

Semiconducting spiral *p*-wave magnets could also serve as spin-filter barriers, analogous to the role of $CrI_3$ in van der Waals junctions [57]. One candidate is $NiI_2$ [18]. Using a tight-binding model of a junction with two such barriers, we find that the spin-filter magnetoresistance also depends on their relative spiral phase (Sec. S7 in Ref. [35]). In multiferroic spiral magnets, an oscillating electric field has been proposed to rotate the moments in the spiral plane through magnetoelectric coupling [ 58 ]. Driving this rotation in one barrier could electrically modulate the relative spiral phase.

In conclusion, the relative spiral phase controls TMR in *p*-wave MTJs while leaving the momentum-dependent net spin polarization of each electrode unchanged. For electrodes of the same chirality, our tight-binding model predicts that a phase shift changes the alignment of the in-plane components of the sublattice current spin polarization across the barrier. To leading order in weak tunneling, $G_+$ has a cosine dependence on $\varphi$, while $G_-$ is phase independent. The TMR changes sign when the conductances cross. Our first-principles calculations show that varying the relative spiral phase in $MnAu_2$/*h*-BN/$MnAu_2$ reduces the TMR at the Fermi energy and reverses its sign over a range of energies above it. Our results identify the relative spiral phase as a new control parameter in *p*-wave MTJs that enables continuous tuning of junction resistance at fixed electrode chiralities, extending the binary readout of conventional MTJs and offering a route to programmable resistive elements for analog spintronics.

## ACKNOWLEDGMENTS

This work was supported by the U.S. Department of Energy, Office of Science, Basic Energy Sciences (Award No. DE-SC0026103) and by the National Science Foundation through the University of Nebraska-Lincoln Materials Research Science and Engineering Center (MRSEC) (Award No. 2614708). Computational resources were provided by the Holland Computing Center at the University of Nebraska.

## DATA AVAILABILITY

There are no publicly available research data or software supporting this manuscript. Requests for further information or data should be sent to the author.

## AI USE DISCLOSURE

The authors used OpenAI’s GPT-6.2 model interactively to edit the manuscript for grammar and clarity and to debug Python scripts used for data analysis. The authors reviewed all suggested edits, verified that the textual revisions preserved the intended meaning, and checked the outputs of the revised scripts.

[*] Corresponding author: tsymbal@unl.edu